\documentclass[conference]{IEEEtran}
\IEEEoverridecommandlockouts
\usepackage{hyperref}
\usepackage{xcolor}
\usepackage{arydshln}
\usepackage{amsmath}
\usepackage{amssymb}
\usepackage{graphicx}
\usepackage{subfig}
\usepackage{orcidlink}
\usepackage{booktabs}
\usepackage{multirow}
\usepackage{makecell}
\usepackage{nicematrix}
\usepackage{graphicx}
\usepackage{subfig}
\usepackage{float}
\usepackage{algorithm,algorithmic}
\usepackage{xcolor}
\usepackage{colortbl}

\def\BibTeX{{\rm B\kern-.05em{\sc i\kern-.025em b}\kern-.08em
    T\kern-.1667em\lower.7ex\hbox{E}\kern-.125emX}}
\begin{document}

\title{Variational Bayesian Inference with Multi-Aspect Neural Guidance for Speech Dereverberation\\
\thanks{This work was supported by the National Natural Science Foundation of China under Grant 62503399.}
}

\author{
\IEEEauthorblockN{
Pengyu Wang$^{1,2}$ \qquad
Bing Yang$^{2,3}$ \qquad
Xiaofei Li$^{2,4}$
}
\IEEEauthorblockA{
$^{1}$
\textit{Zhejiang University}, Hangzhou, China\\
$^{2}$
\textit{Westlake University}, Hangzhou, China\\
$^{3}$
\textit{Tianjin University}, Tianjin, China\\
$^{4}$
\textit{Westlake Institute for Advanced Study}, Hangzhou, China \\
wangpengyu@westlake.edu.cn, yangbing@westlake.edu.cn, lixiaofei@westlake.edu.cn
}
}


\maketitle

\begin{abstract}
Reverberation is a major factor that degrades speech quality, intelligibility, and downstream automatic speech recognition (ASR) performance in indoor speech communication and indoor human-machine interaction systems. 
For speech dereverberation, this paper proposes VING, a variational Bayesian inference (VBI) approach with multi-aspect neural guidance.
Specifically, a probabilistic signal model is formulated under the convolutive transfer function (CTF) approximation, and the clean speech signal is estimated in a maximum a posteriori (MAP) manner.  
Unlike existing methods, such as VINP, that mainly use a neural speech prior to guide VBI, VING employs a multi-task network to provide both the neural speech prior and a neural initialization for VBI. 
Such initialization brings the inference process closer to the target speech from the start, reducing the difficulty of solving the probabilistic signal model, improving performance, and accelerating convergence.
Particularly, a reverberation-aware CTF-length adjustment strategy is proposed to allocate computational resources according to the reverberation level, ensuring sufficient modeling capacity for highly reverberant conditions while avoiding unnecessary computational cost.
Experimental results demonstrate that the proposed method achieves superior overall speech quality, intelligibility, and ASR performance, outperforming existing methods in terms of PESQ, ESTOI, and WER.
\end{abstract}


\section{INTRODUCTION}


Reverberation, caused by the accumulation of reflections and the scattering of sound waves in enclosed spaces, is a major factor that degrades speech quality, speech intelligibility, and the performance of downstream automatic speech recognition (ASR) systems. As a front-end module for indoor speech communication applications and human-machine interaction systems, speech dereverberation aims to recover clean speech from reverberant observations.


Existing speech dereverberation methods can be broadly classified into model-based and data-driven approaches according to their underlying principles. 
Model-based approaches, such as weighted prediction error (WPE) and its variants \cite{nakatani2008blind, yoshioka2012generalization}, are interpretable and stable owing to explicit reverberation modeling.
Nevertheless, their limited ability to exploit rich speech characteristics often constrains dereverberation performance.
In contrast, data-driven approaches rely less on assumptions about the signal model and instead learn speech characteristics directly using deep neural networks (DNNs). 
The most straightforward strategy is to employ discriminative DNNs that learn a direct mapping from degraded speech to direct-path clean speech, either in the time domain \cite{luo2018real} or in the time-frequency domain \cite{zhao2020monaural,hao2021fullsubnet,kothapally2024monaural}.
Different from discriminative DNNs, generative DNNs model the conditional probability of clean speech rather than producing a point estimate.
Representative architectures include diffusion models \cite{richter2023speech, lemercier2023storm} and flow matching \cite{wang25s_interspeech}.
Benefiting from increasingly powerful network architectures, data-driven methods are effective at modeling the temporal and spectral dependencies of speech, leading to advanced speech perceptual quality. 
However, when used as single-channel front-end acoustic systems without joint training, these methods may introduce artifacts that can adversely affect downstream ASR performance \cite{iwamoto22_interspeech}.

Hybrid frameworks combine model-based and data-driven approaches.
They were first developed for unsupervised speech denoising \cite{mysore2011non,bie2022unsupervised} and later extended to unsupervised speech dereverberation \cite{baby2021speech,wang2024rvae}.
A common idea behind these methods is to use variational auto-encoders (VAEs) to learn the prior distribution of clean speech, which then guides the solution of a probabilistic signal model.
Notably, RVAE-EM \cite{wang2024rvae} improves the speech prior using supervised data, while VINP \cite{wang2025vinp} further introduces a variational Bayesian inference framework for arbitrary discriminative DNNs, achieving superior perceptual quality and ASR performance.
Despite these advances, several limitations remain. 
First, these methods typically rely on a single form of neural guidance, namely the neural prior of clean speech, making accurate inference challenging.
Second, fixed-length filters are typically used to model the reverberation, even though heavier reverberation typically requires a longer filter for accurate modeling. As a result, this design may lead to inadequate modeling under heavy reverberation and unnecessary computational cost under weak reverberation.

As a hybrid framework, we propose a \textbf{V}ariational Bayesian \textbf{I}nference (VBI) method with multi-aspect \textbf{N}eural \textbf{G}uidance (\textbf{VING}) for speech dereverberation. 
Under the convolutive transfer function (CTF) approximation \cite{talmon2009relative}, 
VING formulates a probabilistic signal model and performs VBI via a variational expectation-maximization (VEM) algorithm.
The contributions of VING are as follows: 
\begin{enumerate}
\item \textit{Multi-aspect neural guidance: } 
To improve the accuracy and efficiency of VBI, we propose to enhance its optimization through multi-aspect neural guidance.
Specifically, we design a multi-task DNN to provide both the neural speech prior and the neural initialization for VEM, whereas existing methods typically rely only on the former \cite{baby2021speech,wang2024rvae,wang2025vinp}. 
\item \textit{Reverberation-aware CTF-length adjustment strategy: } 
Considering the relationship between the reverberation level and the effective CTF filter length, we adapt the CTF length according to the estimated reverberation time before VBI. 
In contrast to the typical fixed-length CTF filters \cite{baby2021speech,wang2024rvae,wang2025vinp}, the proposed method adaptively sets longer filters under heavy reverberation to ensure accurate modeling and shorter filters under weak reverberation to reduce computational cost. 
As a result, the proposed strategy enables flexible reverberation modeling across various acoustic environments. 
\item \textit{Advanced dereverberation performance: } 
Experimental results on the REVERB Challenge show that VING achieves advanced dereverberation on both simulated and real recordings, with particularly clear advantages under heavy reverberation.
\end{enumerate}
Code and examples are available online at \url{https://github.com/Audio-WestlakeU/VING}.

\section{METHOD}
\label{sec:signal_model_and_baseline}

\subsection{Signal Model}
Considering a single static speaker in an enclosure with stationary noise, the observation of a distant microphone can be modeled in the short-time Fourier transform (STFT) domain under the CTF approximation \cite{talmon2009relative} as
\begin{equation}
\label{eq:sig_model}
\begin{aligned}
    X(f,t)&\approx \mathbf{H}(f)\mathbf{S}(f,t)+W(f,t),
\end{aligned}
\end{equation}
where $f\in[1,F]$, $t\in[1,T]$ and $l\in[0,L-1]$ denote the indices of frequency band, frame and filter tap;
$\mathbf{H}(f)=[H_{L-1}(f),\cdots,H_0(f)]$ and $\mathbf{S}(f,t)=[S(f,t-L+1),\cdots,S(f,t)]^T$ are stacked vectors;
$X(f,t)$, $S(f,t)$ and $W(f,t)$ are STFT coefficients of the observed microphone signal, the direct-path clean speech and the noise, respectively;
$H_l(f)$ is the $l$-th coefficient of the CTF filter at frequency $f$.



We model $S(f,t)$ and $W(f,t)$ as time-variant and time-invariant zero-mean complex-valued Gaussian variables \cite{wang2025vinp}.
The speech prior and likelihood are written as
\begin{equation}
\label{eq_signal_model1}
\begin{aligned}
p(\mathbf{S})&=\prod_{f=1}^{F}\prod_{t=1}^{T}p(S(f,t))\\
&=\prod_{f=1}^{F}\prod_{t=1}^{T}\mathcal{CN}(S(f,t);0,\alpha^{-1}(f,t))\\
\end{aligned}
\end{equation}
and
\begin{equation}
\label{eq_signal_model2}
\begin{aligned}
p(\mathbf{X}|\mathbf{S};\boldsymbol{\theta})&=\prod_{f=1}^{F}\prod_{t=1}^{T}p(X(f,t)|\mathbf{S}(f,t);\boldsymbol{\theta})\\
&=\prod_{f=1}^{F}\prod_{t=1}^{T}\mathcal{CN}(X(f,t);\mathbf{H}(f)\mathbf{S}(f,t),\delta^{-1}(f)),
\end{aligned}
\end{equation}
where $\alpha(f,t)$ and $\delta(f)$ are precisions of Gaussian distributions; 
boldface symbols without indices such as $\mathbf{X}\in\mathbb{C}^{F\times T}$, $\mathbf{S}\in\mathbb{C}^{F\times T}$, $\mathbf{H}\in\mathbb{C}^{F\times L}$, $\boldsymbol{\alpha}\in\mathbb{R}^{F\times T}$ and $\boldsymbol{\delta}\in\mathbb{R}^{F}$ denote matrices formed by collecting the corresponding scalar quantities across all indices;
$\boldsymbol{\theta}=\{ \mathbf{H},\boldsymbol{\delta} \}$ represents the model parameters related to signal propagation.
The goal of dereverberation can be expressed as inferring clean speech $\mathbf{S}$ given observation $\mathbf{X}$.


\subsection{Variational Bayesian Inference with Multi-Aspect Neural
Guidance}
\begin{figure}[!htbp]
    \centering
    \includegraphics[width=\linewidth]{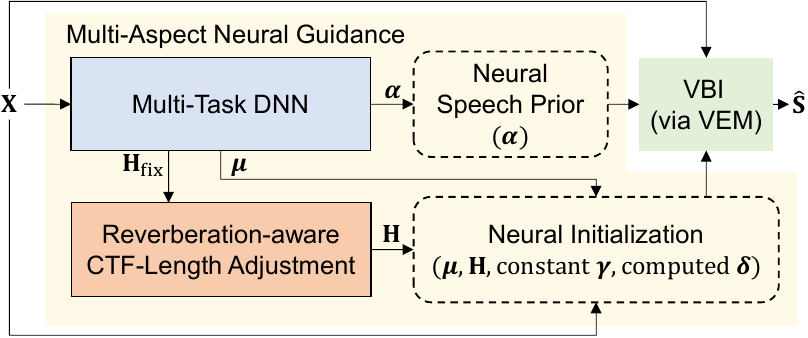}
    \caption{Overview of VING}
    \label{fig:overview}
\end{figure}

VBI is a widely used approach for solving hierarchical probabilistic models.
Recently, the VBI-based method VINP \cite{wang2025vinp} proposed to use a discriminative DNN to predict the parameter $\alpha$ of clean speech prior, and then perform VEM iterations to solve the probabilistic signal model accordingly. 
However, VINP still has two main limitations. 
First, besides the speech prior, initialization is also crucial to VEM convergence, yet it is still determined empirically rather than in a data-driven manner. 
Second, the effective CTF length is theoretically related to the reverberation level, with heavier reverberation requiring a longer filter for accurate modeling. 
However, VINP uses a fixed CTF length, which may lead to inaccurate modeling under heavy reverberation and unnecessary computational cost under weak reverberation.
To address these limitations, we propose VING, a VBI-based method for solving the probabilistic signal model.
Unlike existing methods, VING proposes a multi-task DNN to provide multi-aspect neural guidance for VBI, including the neural speech prior and neural initialization for VEM, thus enabling more accurate and efficient inference.
Particularly, VING proposes a reverberation-aware CTF-length adjustment strategy, which adapts the CTF length according to the estimated reverberation time, thereby achieving flexible modeling of reverberation.
A brief overview of VING is presented in Fig. \ref{fig:overview}. 
The VBI process and the multi-aspect neural guidance are detailed below.

\begin{figure*}[!htbp]
    \centering
    \includegraphics[width=0.95\linewidth]{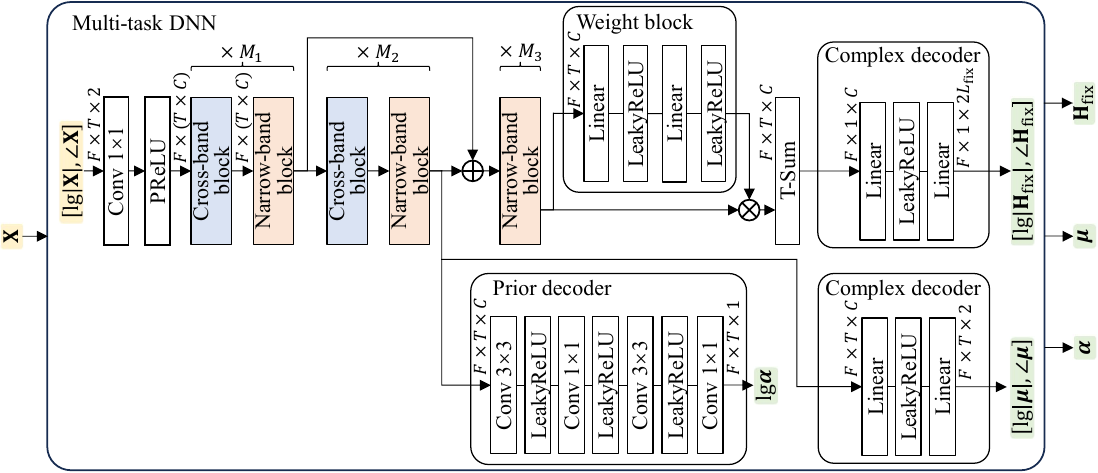}
    \caption{DNN architecture of VING}
    \label{fig:DNN}
\end{figure*}

\subsubsection{Variational Bayesian Inference}
We adopt the VEM algorithm in VINP \cite{wang2025vinp} for variational Bayesian inference. 
Given the parameter $\boldsymbol{\alpha}$ of the clean speech prior distribution (see Section \ref{sec:guidance} for details), the probabilistic signal model is solved through alternating E-steps and M-steps.

The E-step updates the posterior of clean speech $\mathbf{S}$ as
\begin{equation}
\label{eq:postrior}
\begin{aligned}
    p(S(f,t)|\mathbf{X};\boldsymbol{\theta})
    &\approx 
    \mathcal{CN}(S(f,t);\mu(f,t),\gamma^{-1}(f,t)),  
\end{aligned}
\end{equation}
where 
\begin{equation}
\label{eq:estep1}
\begin{aligned}
    \gamma(f,t)&=\alpha(f,t)+\delta(f)||\mathbf{H}(f)||_2^2\\
\end{aligned}
\end{equation}
and
\begin{equation}
\begin{aligned}    
\label{eq:estep2}
    \mu(f,t)&=\gamma^{-1}(f,t)\delta(f)\\
    &\times\sum_{l=0}^{L-1} H_l^*(f)\left[X(f,t+l)-\mathbf{H}_{ \setminus l}(f)\boldsymbol{\mu}_{\mathrm{pre}}(f,t+l)\right].
\end{aligned}
\end{equation}
Here, $\mathbf{H}_{\backslash l}(f)$ refers to $\mathbf{H}(f)$ with the $l$-th entry set to zero;
${\boldsymbol{\mu}}_{\mathrm{pre}}(f,t+l)$$=$$\left[{\mu}_{\mathrm{pre}}(f,t+l-L+1),\cdots,{\mu}_{\mathrm{pre}}(f,t+l)\right]^T$;
$({\cdot})_{\mathrm{pre}}$ is the estimate from the previous iteration.
Exponential moving average is utilized to smooth the estimates \cite{wang2025vinp} as
\begin{equation}
\label{eq:ema1}
\begin{aligned}
\mu (f,t)=0.7\mu_{\mathrm{pre}}(f,t)+0.3\mu(f,t)
\end{aligned}
\end{equation}
and
\begin{equation}
\label{eq:ema2}
\begin{aligned}
\gamma^{-1} (f,t)=0.7\gamma^{-1}_{\mathrm{pre}}(f,t)+0.3\gamma^{-1}(f,t).
\end{aligned}
\end{equation}
For simplicity, we define matrices $\boldsymbol{\mu}\in\mathbb{C}^{F \times T}$ and $\boldsymbol{\gamma}\in\mathbb{R}^{F \times T}$ in the following description.
In each iteration, the clean speech is obtained by the maximum a posteriori (MAP) estimation, written as $\hat{\mathbf{S}}=\boldsymbol{\mu}$.

The M-step updates the model parameters $\boldsymbol{\delta}$ and $\mathbf{H}$ as
\begin{equation}
\label{eq:mstep1}
\begin{aligned}
    &\delta(f)
    =T/ \sum_{t=1}^T\left[|X(f,t)|^2-2\mathrm{Re}\{X^*(f,t)\mathbf{H}(f)\left<\mathbf{S}(f,t)\right>_{\mathbf{S}}\}\right.\\
    &\quad\quad+\left.\mathbf{H}(f)\left<\mathbf{S}(f,t)\mathbf{S}^H(f,t)\right>_{\mathbf{S}}\mathbf{H}^H(f)\right],\\
\end{aligned}
\end{equation}
and
\begin{equation}
\label{eq:mstep2}
\begin{aligned}
    &{\mathbf{H}}(f)\\
    &=\left[ \sum_{t=1}^T X(f,t)\left<\mathbf{S}^H(f,t)\right>_{\mathbf{S}}\right]\left[ \sum_{t=1}^T \left<\mathbf{S}(f,t)\mathbf{S}^H(f,t)\right>_{\mathbf{S}}\right]^{-1},
\end{aligned}
\end{equation}
where
\begin{equation}
\begin{aligned}
    &\left<\mathbf{S}(f,t)\right>_{\mathbf{S}}=\boldsymbol{\mu}(f,t)=[\mu(f,t-L+1),\cdots,\mu(f,t)]^T\\
\end{aligned}
\end{equation}
and
\begin{equation}
\begin{aligned}
    &\left<\mathbf{S}(f,t)\mathbf{S}^H(f,t)\right>_{\mathbf{S}}
    =\boldsymbol{\mu}(f,t)\boldsymbol{\mu}^H(f,t)\\
    &\quad \quad \quad \quad \quad \quad+\mathrm{diag}([\gamma^{-1}(f,t-L+1),\cdots,\gamma^{-1}(f,t)]).
\end{aligned}
\end{equation}

\subsubsection{Multi-Aspect Neural Guidance}
\label{sec:guidance}


To improve the convergence speed and final performance of VBI, we propose a multi-aspect guidance scheme that provides both the speech prior parameter $\boldsymbol{\alpha}$ and the high-quality initialization for VEM, i.e., the initial $\boldsymbol{\mu}$, $\boldsymbol{\gamma}$, $\boldsymbol{\delta}$ and an adaptive-length $\mathbf{H}$.

Since $\boldsymbol{\alpha}$, $\boldsymbol{\mu}$, and $\mathbf{H}$ have clear physical meanings, 
the multi-task DNN shown in Fig.~\ref{fig:DNN} is employed to predict $\boldsymbol{\alpha}$, $\boldsymbol{\mu}$, and a fixed-length approximation $\mathbf{H}_{\mathrm{fix}}$ of the CTF filter $\mathbf{H}$ with an empirically sufficient length $L_{\mathrm{fix}}$ as
\begin{equation}
\label{eq:neural_init}
\boldsymbol{\alpha},\boldsymbol{\mu},\mathbf{H}_{\mathrm{fix}}=f_\text{DNN}(\mathbf{X}).
\end{equation}

The observation $\mathbf{X}$ is decomposed into log-magnitude and phase and fed into the DNN.
A convolutional layer first expands the feature dimension to $C$, after which alternating $M_1 + M_2$ cross-band and narrow-band blocks are used to capture the full-band and narrow-band characteristics of speech and extract the clean-speech embedding.
The cross-band block consists of convolution and linear layers along the frequency dimension as in \cite{10423815}.
The narrow-band block consists of multiple temporal Mamba \cite{gu2024mamba} layers as in \cite{wang2025vinp}.
The clean speech embedding serves two roles: it is used not only to estimate the speech-related outputs $\boldsymbol\alpha$ and $\boldsymbol\mu$, but also to estimate the CTF filter $\mathbf{H}_\mathrm{fix}$.
For CTF estimation, inspired by Rec-RIR~\cite{wang2026recrirmonauralblindroom}, the clean speech embedding is fused by element-wise addition with the intermediate embedding produced by the first $M_1$ alternating cross-band and narrow-band blocks.
Under the narrow-band filtering formulation of the CTF approximation, the fused representation is then fed into $M_3$ narrow-band blocks to extract frame-wise spatial features. 
Using the time-invariant CTF assumption, a weight block aggregates these features across frames to obtain the CTF embedding.
Finally, decoders are employed to transform the embeddings of clean speech and CTF filter into $\boldsymbol{\alpha}$, $\boldsymbol{\mu}$ and $\mathbf{H}_{\mathrm{fix}}$.
For complex-valued $\boldsymbol{\mu}$ and $\mathbf{H}_{\mathrm{fix}}$, fully connected decoders are used to predict their log-magnitude and phase.
For real-valued $\boldsymbol{\alpha}$, its logarithmic representation is decoded using a depthwise separable convolutional decoder \cite{chollet2017xception}, where the 3$\times$3 convolutions are configured with $C$ groups.


The following loss function is used for training, written as
\begin{equation}
\label{eq:loss}
    \mathcal{L}=\mathcal{L}_{\boldsymbol \alpha}+\mathcal{L}_{\boldsymbol \mu}+\mathcal{L}_{\mathbf{H}},
\end{equation}
where
\begin{equation}
\mathcal{L}_{\boldsymbol \alpha}=\mathrm{E}_{\mathrm{data},f,t}\left[\ln \frac{|S(f,t)|^2+\epsilon}{\alpha^{-1}(f,t)+\epsilon}+\frac{\alpha^{-1}(f,t)+\epsilon}{|S(f,t)|^2+\epsilon}-1\right],
\end{equation}
is the KL divergence between estimated and ground truth speech priors, $\epsilon=10^{-4}$ is a small constant added for numerical stability \cite{wang2025vinp},
\begin{equation}
\label{eq:l_mu}
\begin{aligned}
\mathcal{L}_{\boldsymbol \mu}&=\frac{1}{FT}\mathrm{E}_{\mathrm{data}}\left[||\mathbf{S}|-|\boldsymbol{\mu}||+|\mathrm{Re}\{\mathbf{S}\}-\mathrm{Re}\{\boldsymbol{\mu}\}|\right.\\
&\left.+|\mathrm{Im}\{\mathbf{S}\}-\mathrm{Im}\{\boldsymbol{\mu}\}|
\right]
\end{aligned}
\end{equation}
and
\begin{equation}
\begin{aligned}
\mathcal{L}_{\mathbf{H}}&=\frac{1}{FT}\mathrm{E}_{\mathrm{data}}\left[||\mathbf{X}|-|\mathbf{H}_{\mathrm{fix}}\circledast\mathbf{S}||+|\mathrm{Re}\{\mathbf{X}\}\right.\\
&\left.-\mathrm{Re}\{\mathbf{H}_{\mathrm{fix}}\circledast\mathbf{S}\}|
+|\mathrm{Im}\{\mathbf{X}\}-\mathrm{Im}\{\mathbf{H}_{\mathrm{fix}}\circledast\mathbf{S}\}|
\right]
\end{aligned}
\end{equation}
are used to learn the prediction of complex-valued $\boldsymbol{\mu}$ and $\mathbf{H}_{\mathrm{fix}}$, $\circledast$ denotes convolution along the frame axis \cite{wang2026recrirmonauralblindroom}.

The proposed DNN predicts an $L_{\mathrm{fix}}$-length CTF filter $\mathbf{H}_{\mathrm{fix}}$ in (\ref{eq:neural_init}).
In theory, the effective non-zero length of the CTF filter should be related to the reverberation level.
We therefore adopt a reverberation-aware CTF-length adjustment strategy before VBI.
Specifically, the predicted $\mathbf{H}_{\mathrm{fix}}$ is first used to estimate the reverberation time RT35 through Schroeder curve integration~\cite{schroeder1965new} and pseudo intrusive measurement~\cite{wang2025vinp}. 
Then, the predicted $\mathbf{H}_{\mathrm{fix}}$ is padded or truncated into a $L$-length initial CTF filter $\mathbf{H}$ as
\begin{equation}
\label{eq:adaptive_CTF}
    L=\lceil { \hat T_{35}f_s}/{hop}\rceil,
\end{equation}
where $\hat T_{35}$ is the estimated RT35, $f_s$ is the sampling rate, and $hop$ is the STFT hop length.
Here, RT35 is selected to ensure modeling of the primary reverberant components while avoiding unnecessary computational cost.


Since $L_{\mu}$ in (\ref{eq:l_mu}) supervises the initial $\boldsymbol{\mu}$ toward $\mathbf{S}$, we treat it as sufficiently accurate and initialize $\boldsymbol{\gamma}$ to a large constant to indicate high estimation confidence
\begin{equation}
\label{eq:init_gamma}
    \gamma(f,t)=10^{8}.
\end{equation}
The initial $\boldsymbol{\delta}$ is then obtained by applying the M-step update in (\ref{eq:mstep1}) with the initialized $\boldsymbol{\mu}$, $\boldsymbol{\gamma}$, and $\mathbf{H}$, avoiding an additional heuristic setting.
Algorithm \ref{algo:VBI} summarizes the procedure of VING.
Table \ref{tab:differences} summarizes the key differences between VINP and the proposed VING.

\begin{algorithm}[!htbp]
    \renewcommand{\algorithmicrequire}{\textbf{Input:}}
    \renewcommand{\algorithmicensure}{\textbf{Output:}}
    \caption{VING}
    \label{algo:VBI}
    \begin{algorithmic}
        \REQUIRE Observation $\mathbf{X}$

        \textbf{Multi-aspect neural guidance:}
            \STATE \quad Predict $\boldsymbol{\alpha}$ and initialize $\boldsymbol{\mu}$, $\mathbf{H}_{\mathrm{fix}}$ using (\ref{eq:neural_init})
            \STATE \quad Pad or truncate $\mathbf{H}_{\mathrm{fix}}$ to initialize $\mathbf{H}$ using (\ref{eq:adaptive_CTF})
            \STATE \quad Initialize $\boldsymbol{\gamma}$ and $\boldsymbol{\delta}$ using (\ref{eq:init_gamma}), (\ref{eq:mstep1})

        \textbf{Variational Bayesian inference:}
        \STATE \quad \textbf{Repeat}
            \STATE \quad \quad \parbox[t]{\dimexpr\linewidth-2\algorithmicindent\relax}{E-step: update the posterior of clean speech via (\ref{eq:estep1}), (\ref{eq:estep2}), (\ref{eq:ema1}), (\ref{eq:ema2})}
            \STATE \quad \quad M-step: update the parameter estimates via (\ref{eq:mstep1}), (\ref{eq:mstep2})
        \STATE \quad \textbf{Until} {the maximum number of iterations is reached}

        \ENSURE Clean speech spectrum $\hat{\mathbf{S}}=\boldsymbol{\mu}$
    \end{algorithmic}
\end{algorithm}

\begin{table}[!ht]
    \centering
    \renewcommand\arraystretch{1.2}
    \caption{Key differences between VINP and VING}
    \resizebox{\linewidth}{!}{
    \begin{tabular}{|c|c|c|c|}
         \Xhline{0.4pt}
         Guidance&Parameters&VINP&\textbf{VING}\\
         \Xhline{0.4pt}
         Prior&$\boldsymbol{\alpha}$&DNN-based&DNN-based\\
         \Xhline{0.4pt}
         &$\boldsymbol{\mu}$&Empirical&DNN-based\\
         VEM&$\boldsymbol{\gamma}$&Empirical&Empirical\\
         Initialization&$\mathbf{H}$&Empirical&DNN-based, adaptive length\\
         &$\boldsymbol{\delta}$&Empirical&Calculated\\
         \Xhline{0.4pt}
    \end{tabular}
    }
    \label{tab:differences}
\end{table}

\section{EXPERIMENTS}

\begin{table*}[ht]
\centering
\renewcommand\arraystretch{1.2}
\caption{Dereverberation results on REVERB Challenge. VING (0 iter.) and VING (100 iter.) denote the proposed method with 0 and 100 VEM iterations, respectively.
VINP corresponds to the VINP-oSpatialNet variant in \cite{wang2025vinp}. All methods are trained on the same dataset}
\label{tab:results_SD}
\resizebox{\textwidth}{!}{
\begin{tabular}{|c|c|c|c|c|c|c|c|c|c|c|c|c|c|}
    \Xhline{0.4pt}
    \multirow{3}{*}{Method}&\multicolumn{5}{c|}{SimData}&\multicolumn{3}{c|}{RealData}&\multicolumn{5}{c|}{SimData-hard} \\
    \Xcline{2-14}{0.4pt}
    &\multirow{2}{*}{PESQ$\uparrow$}&\multirow{2}{*}{ESTOI$\uparrow$}&DNS&\multicolumn{2}{c|}{WER~(\%)$\downarrow$}&DNS&\multicolumn{2}{c|}{WER~(\%)$\downarrow$}&\multirow{2}{*}{PESQ$\uparrow$}&\multirow{2}{*}{ESTOI$\uparrow$}&DNS&\multicolumn{2}{c|}{WER~(\%)$\downarrow$}\\
    \Xcline{5-6}{0.4pt}
    \Xcline{8-9}{0.4pt}
    \Xcline{13-14}{0.4pt}
    &&&MOS$\uparrow$&tiny&medium&MOS$\uparrow$&tiny&medium&&&MOS$\uparrow$&tiny&medium\\
    \Xhline{0.4pt}
    Unprocessed&1.48&0.70&3.20&13.3&4.6&2.82&20.4&5.6&1.21&0.51&2.77&20.6&5.5\\
    Clean&-&-&3.90&7.4&4.0&-&-&-&-&-&3.90&7.4&4.0\\
    \Xhline{0.4pt}
    GWPE~\cite{yoshioka2012generalization}&1.55&0.72&3.22&12.4&4.6&2.83&18.4&5.5&1.23&0.53&2.80&19.8&5.5\\
    StoRM~\cite{lemercier2023storm}&2.36&0.86&3.93&11.0&5.1&3.94&17.0&7.2&1.86&0.81&\textbf{3.87}&18.1&7.6\\
    CMGAN~\cite{abdulatif2024cmgan}&2.80&0.90&3.79&9.6&4.4&\textbf{3.99}&10.6&4.6&2.46&0.86&3.78&12.0&5.0\\
    VINP ~\cite{wang2025vinp}&2.82&0.90&3.86&8.2&4.2&3.80&9.1&4.4&2.24&0.85&3.70&9.6&4.5\\
    \Xhline{0.4pt}
    \textbf{VING (0 iter.)}&\textbf{3.24}&0.93&\textbf{3.97}&8.4&\textbf{4.1}&3.96&9.6&4.7&2.72&0.91&3.86&9.3&4.5\\
    \textbf{VING (100 iter.)}&3.19&\textbf{0.94}&3.93&\textbf{8.0}&\textbf{4.1}&3.92&\textbf{8.9}&\textbf{4.3}&\textbf{2.86}&\textbf{0.93}&3.84&\textbf{8.2}&\textbf{4.3}\\
    \Xhline{0.4pt}
\end{tabular}}
\end{table*}

\subsection{Datasets}
The training set consists of simulated speech data generated following VINP~\cite{wang2025vinp} at a sampling rate of 16 kHz.
The reverberant speech is generated by convolving clean speech with simulated RIRs and subsequently adding noise.
The clean speech is sourced from 200-hour high-quality utterances in DNS Challenge \cite{reddy2020interspeech}, VCTK \cite{valentini2016investigating}, and EARS \cite{richter2024ears}.
The RIRs are simulated using gpuRIR~\cite{diaz2021gpurir}. 
We generate 100,000 reverberant RIRs, with RT60 values uniformly sampled between 0.4 s and 1.5 s. 
Noise signals are randomly selected from NOISEX-92 \cite{varga1993assessment} and the training set of REVERB Challenge \cite{kinoshita2013reverb}. The signal-to-noise ratio (SNR) is randomly set from 5 dB to 20 dB. 

For evaluation, we use the official test set of REVERB Challenge \cite{kinoshita2013reverb}, including SimData (with RT60s of 0.25~s, 0.5~s and 0.7~s) and RealData (with RT60s of 0.7~s).
To evaluate under more challenging conditions, we additionally construct a SimData-hard subset by replacing the original measured RIRs in SimData with measured RIRs selected from ACE Challenge~\cite{eaton2016estimation} and NaturalReverb~\cite{traer2016statistics}, using only those with RT60s greater than 0.7~s.
The mean, median and maximum RT60s of SimData-hard are 1.1~s, 1.2~s and 1.8~s, respectively, with the maximum slightly exceeding the training range.
SNR is 20 dB in both SimData and SimData-hard.

\subsection{Configurations}
For VING, the STFT windows are Hann with a length of 512 samples and 75\% overlap.
For the proposed DNN, we set $M_1=2$, $M_2=6$, $M_3=6$, $C=96$ and $L_\mathrm{fix}=60$.
The network has 3.1 M parameters and a computational complexity of 62.2 GMACs/s.
The training utterances are segmented into 4~s.
We use the AdamW optimizer \cite{loshchilov2017decoupled} with learning rate $lr=0.001\times0.9^{epoch}$ for training.
The batch size is set to 16.

\begin{figure}[!htbp]
    \centering
    \subfloat{
        \includegraphics[width=0.49\linewidth]{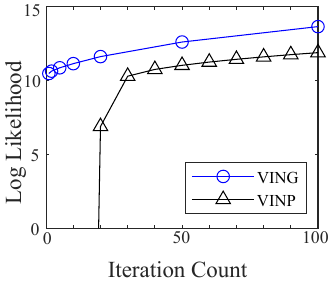}
        }
    \subfloat{
        \includegraphics[width=0.49\linewidth]{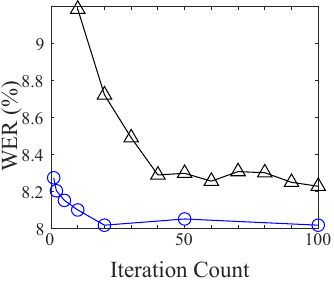}
        }
    \caption{Log likelihood and WER (tiny) versus VEM iterations on SimData}
    \label{fig:curve}
\end{figure}

\begin{table}[!ht]
    \centering
    \renewcommand\arraystretch{1.2}
    \caption{Performance with various VEM initialization strategy (100 iter.)}
    \resizebox{\linewidth}{!}{
    \begin{tabular}{|c|c|c|c|c|c|}
         \Xhline{0.4pt}
         \multirow{2}{*}{Initial $\boldsymbol{\mu}$}&\multirow{2}{*}{Initial $\mathbf{H}$}&\multicolumn{2}{c|}{SimData}&\multicolumn{2}{c|}{SimData-hard}\\
         \Xcline{3-6}{0.4pt}
         &&PESQ$\uparrow$& WER$\downarrow$&PESQ$\uparrow$& WER$\downarrow$\\
         \Xhline{0.4pt}
         \textbf{prop.}&\textbf{prop.}&\textbf{3.19}&\textbf{8.0}\%&\textbf{2.86}&\textbf{8.2}\%\\
         \Xhline{0.4pt}
         prop.&$\mathbf{H}(f)$$=$$[$$0$$,$$\cdots$$,$$0$$,$$1$$]$&3.01&8.2\%&2.39&9.3\%\\
         $\boldsymbol{\mu}=\mathbf{0}$&prop.&2.41&8.5\%&1.74&10.0\%\\
         $\boldsymbol{\mu}=\mathbf{X}$&prop.&1.91&9.8\%&1.75&11.5\%\\
         \Xhline{0.4pt}
    \end{tabular}
    }
    \label{tab:ablation_init}
\end{table}
\begin{table}[!ht]
    \centering
    \renewcommand\arraystretch{1.2}
    \caption{Performance with various loss functions}
    \begin{tabular}{|c|c|c|c|c|c|}
         \Xhline{0.4pt}
         \multirow{2}{*}{Loss function}&\multirow{2}{*}{Iter.}&\multicolumn{2}{c|}{SimData}&\multicolumn{2}{c|}{SimData-hard}\\
         \Xcline{3-6}{0.4pt}
         && PESQ$\uparrow$& WER$\downarrow$ & PESQ$\uparrow$ & WER$\downarrow$\\
         \Xhline{0.4pt}
         \textbf{Full $\mathcal{L}_{\boldsymbol{\alpha}}$$+$$\mathcal{L}_{\boldsymbol{\mu}}$$+$$\mathcal{L}_{\mathbf{H}}$} &100& 3.19&\textbf{8.0}\%&\textbf{2.86}&\textbf{8.2}\% \\
         \textbf{Full $\mathcal{L}_{\boldsymbol{\alpha}}$$+$$\mathcal{L}_{\boldsymbol{\mu}}$$+$$\mathcal{L}_{\mathbf{H}}$} &0& \textbf{3.24}&8.4\%&2.72&9.3\% \\
         \Xhline{0.4pt}
         $\mathcal{L}_{\boldsymbol{\alpha}}$$+$$\mathcal{L}_{\boldsymbol{\mu}}$&0&3.14&8.4\%&2.75&9.6\% \\
         $\mathcal{L}_{\boldsymbol{\mu}}$&0&3.12&8.4\%&2.53&10.1\% \\
         \Xhline{0.4pt}
    \end{tabular}
    \label{tab:ablation_loss}
\end{table}
\begin{table*}[!ht]
    \centering
    \renewcommand\arraystretch{1.2}
    \caption{Ablation study on CTF length (100 iter.)}
    \begin{tabular}{|c|c|c|c|c|c|c|c|}
         \Xhline{0.4pt}
         \multirow{2}{*}{Method}&\multirow{2}{*}{CTF length}&\multicolumn{3}{c|}{SimData}&\multicolumn{3}{c|}{SimData-hard}\\
         \Xcline{3-8}{0.4pt}
         &&Avg. $L$& PESQ$\uparrow$&WER$\downarrow$&Avg. $L$& PESQ$\uparrow$& WER$\downarrow$\\
         \Xhline{0.4pt}
         \multirow{3}{*}{\textbf{VING}}&\textbf{Adaptive}&31.4&\textbf{3.19}&\textbf{8.0}\%&62.1&\textbf{2.86}&\textbf{8.2}\%\\
         &fixed $L=30$&30&3.16&\textbf{8.0}\%&30&2.45&9.0\% \\
         &fixed $L=60$&60&\textbf{3.19}&\textbf{8.0}\%&60&2.82&\textbf{8.2}\% \\
         \Xhline{0.4pt}
         \multirow{2}{*}{VINP~\cite{wang2025vinp}}&fixed $L=30$&30&2.82&8.2\%&30&2.24&9.6\%\\
         &fixed $L=60$&60&2.82&8.3\%&60&2.51&8.7\%\\
         \Xhline{0.4pt}
    \end{tabular}
    \label{tab:ablation_ctflen}
\end{table*}

\subsection{Experimental Results and Analysis}
\subsubsection{Comparison}
Experimental results are shown in Table \ref{tab:results_SD}.
PESQ \cite{rix2001perceptual} and DNSMOS \cite{reddy2021dnsmos} are used to evaluate speech quality.
ESTOI \cite{jensen2016algorithm} is used to evaluate intelligibility.
WER with pre-trained Whisper \cite{radford2023whisper} is used to evaluate ASR.
It can be seen that the proposed VING variants achieve leading performance on almost all metrics.
Even without VBI, VING (0 iter.) already achieves advanced speech dereverberation performance, indicating that the proposed multi-aspect neural guidance alone can provide high-quality speech estimates.
Applying VBI, VING (100 iter.) further improves ESTOI and decreases WER, yielding additional gains in speech intelligibility and ASR performance.
This benefit is particularly evident on RealData and SimData-hard.
This may be because heavy reverberation is difficult for a one-shot neural estimate.
In contrast, VBI further refines the initial estimates via iterative inference according to the theoretical signal model.
Moreover, the reverberation-aware CTF-length adjustment may provide more model capacity under severe reverberation, which could help explain the larger gains observed under more challenging conditions.
On SimData, VBI causes only a slight decrease in PESQ (0.05, 1.5\%), whereas on SimData-hard it brings a much more noticeable PESQ improvement (0.14, 5.1\%). 
We consider the latter more practically meaningful, not only because the gain is larger, but also because improvements under heavy reverberation are of greater practical interest in real-world applications, where users are more sensitive to severe speech degradation.
Meanwhile, the decrease in DNSMOS after applying VBI is marginal, and the resulting DNSMOS of both VING (0 iter.) and VING (100 iter.) remain comparable to clean speech and advanced generative methods.
In summary, VING can be used either as an advanced dereverberation DNN or a hybrid framework, depending on the target objective and computational budget.

Fig. \ref{fig:curve} shows the log likelihood and WER versus the number of VEM iterations on SimData.
Compared with VINP, VING changes the subsequent VBI optimization behavior and leads to better solutions with fewer iterations, rather than merely improving the initial estimate, which further highlights the importance of the proposed neural guidance.

\subsubsection{Ablation Study on Multi-Aspect Neural Guidance}
Table \ref{tab:ablation_init} shows the impact of different initialization strategies for both the posterior mean $\boldsymbol{\mu}$ and CTF filter $\mathbf{H}$ before VBI optimization on various test sets.
In the experiments, we compare the performance of the proposed neural initialization (prop.) with that of naive heuristic initializations ($\mathbf{H}(f)=[0,\cdots,0,1]$, $\boldsymbol{\mu}=\mathbf{0}$ or $\boldsymbol{\mu}=\mathbf{X}$) after 100 iterations.
The results demonstrate that the proposed neural initialization consistently leads to the best PESQ and WER (tiny) compared with heuristic initializations.

\subsubsection{Ablation Study on Multi-Task Network}

Since the proposed method employs a multi-task network architecture, we design ablation experiments to investigate whether different tasks interfere with each other.
Since the initial posterior mean can be regarded as an estimate of the clean speech spectrum, we retain the loss $\mathcal{L}_{\boldsymbol{\mu}}$ and remove the other loss terms one by one to evaluate the impact of each loss component on the overall performance, as shown in Table \ref{tab:ablation_loss}.
Using only $\mathcal{L}_{\boldsymbol{\mu}}$ degenerates VING into a plain discriminative DNN, whose performance is the worst.
Adding $\mathcal{L}_{\boldsymbol{\alpha}}$ and $\mathcal{L}_{\mathbf{H}}$ further improves performance, likely through more robust shared representations and cross-task transfer \cite{zhang2021survey}.
The proposed full loss achieves the best overall trade-off and is the only configuration that supports the complete VING pipeline, highlighting the critical role of the proposed multi-task learning strategy.

\subsubsection{Ablation Study on CTF Length}
\begin{figure}[t]
    \centering
    \includegraphics[width=0.85\linewidth]{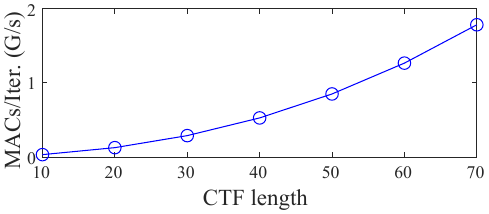}
    \caption{Computational complexity of VBI versus CTF length}
    \label{fig:MAC}
\end{figure}

To investigate the impact of the CTF length on both dereverberation performance and computational cost, and to demonstrate the effectiveness of the proposed reverberation-aware CTF-length adjustment strategy, we design an ablation study on different CTF lengths.
Table~\ref{tab:ablation_ctflen} presents the performance of VING and VINP under different CTF length configurations.
For both VING and VINP, a longer CTF is necessary under heavy reverberation, whereas under mild reverberation, a shorter CTF achieves comparable ASR performance with lower computational cost. 
Fig.~\ref{fig:MAC} illustrates the nonlinear growth of the VBI computational cost with respect to the CTF length.
Average CTF lengths of 31.4, 62.1, 30 and 60 correspond to per-iteration computational costs of 0.32, 1.37, 0.29 and 1.27 GMACs/s in VING. 
The proposed CTF-length adjustment strategy flexibly adapts the CTF length to acoustic conditions, achieving satisfactory dereverberation across various reverberation levels while avoiding unnecessary computational cost.

\section{CONCLUSIONS}

This work proposes VING for speech dereverberation, which exploits multiple neural outputs to guide efficient variational Bayesian inference under a probabilistic signal model. 
Specifically, a multi-task DNN is designed to provide both the neural speech prior and the neural initialization for VEM, while a reverberation-aware strategy is proposed to adaptively adjust the CTF length. 
Experimental results demonstrate that VING achieves advanced speech quality, intelligibility, and ASR performance, indicating its potential as a front-end module for indoor speech communication applications and human-machine interaction systems.

\section{Generative AI Use Disclosure}
During the preparation of this work, the authors used ChatGPT to assist with language polishing.
The authors take full responsibility for the final manuscript.

\bibliographystyle{IEEEtran}
\bibliography{refs}

@article{talmon2009relative,
  title={Relative transfer function identification using convolutive transfer function approximation},
  author={Talmon, R. and Cohen, I. and Gannot, S.},
  journal={IEEE Transactions on Audio, Speech, and Language Processing},
  volume={17},
  number={4},
  pages={546--555},
  year={2009},
  publisher={IEEE}
}

@inproceedings{reddy2021dnsmos,
  title={DNSMOS: A non-intrusive perceptual objective speech quality metric to evaluate noise suppressors},
  author={Reddy, Chandan KA and Gopal, Vishak and Cutler, Ross},
  booktitle={ICASSP 2021-2021 IEEE International Conference on Acoustics, Speech and Signal Processing (ICASSP)},
  pages={6493--6497},
  year={2021},
  organization={IEEE}
}

@inproceedings{rix2001perceptual,
  title={Perceptual evaluation of speech quality (PESQ)-a new method for speech quality assessment of telephone networks and codecs},
  author={Rix, Antony W and Beerends, John G and Hollier, Michael P and Hekstra, Andries P},
  booktitle={2001 IEEE International Conference on Acoustics, Speech, and Signal Processing. Proceedings (Cat. No. 01CH37221)},
  volume={2},
  pages={749--752},
  year={2001},
  organization={IEEE}
}

@article{jensen2016algorithm,
  title={An algorithm for predicting the intelligibility of speech masked by modulated noise maskers},
  author={Jensen, Jesper and Taal, Cees H},
  journal={IEEE/ACM Transactions on Audio, Speech, and Language Processing},
  volume={24},
  number={11},
  pages={2009--2022},
  year={2016},
  publisher={IEEE}
}

@inproceedings{hao2021fullsubnet,
  title={Fullsubnet: A full-band and sub-band fusion model for real-time single-channel speech enhancement},
  author={Hao, Xiang and Su, Xiangdong and Horaud, Radu and Li, Xiaofei},
  booktitle={ICASSP 2021-2021 IEEE International Conference on Acoustics, Speech and Signal Processing (ICASSP)},
  pages={6633--6637},
  year={2021},
  organization={IEEE}
}

@article{zhao2020monaural,
  title={Monaural speech dereverberation using temporal convolutional networks with self attention},
  author={Zhao, Yan and Wang, DeLiang and Xu, Buye and Zhang, Tao},
  journal={IEEE/ACM Transactions on Audio, Speech, and Language Processing},
  volume={28},
  pages={1598--1607},
  year={2020},
  publisher={IEEE}
}

@article{richter2023speech,
  title={Speech enhancement and dereverberation with diffusion-based generative models},
  author={Richter, Julius and Welker, Simon and Lemercier, Jean-Marie and Lay, Bunlong and Gerkmann, Timo},
  journal={IEEE/ACM Transactions on Audio, Speech, and Language Processing},
  volume={31},
  pages={2351--2364},
  year={2023},
  publisher={IEEE}
}

@ARTICLE{10423815,
  author={Quan, C. and Li, X.},
  journal={IEEE/ACM Transactions on Audio, Speech, and Language Processing}, 
  title={SpatialNet: Extensively Learning Spatial Information for Multichannel Joint Speech Separation, Denoising and Dereverberation}, 
  year={2024},
  volume={32},
  number={},
  pages={1310-1323},
  doi={10.1109/TASLP.2024.3357036}}

@inproceedings{wang2024rvae,
  title={RVAE-EM: Generative speech dereverberation based on recurrent variational auto-encoder and convolutive transfer function},
  author={Wang, Pengyu and Li, Xiaofei},
  booktitle={ICASSP 2024-2024 IEEE International Conference on Acoustics, Speech and Signal Processing (ICASSP)},
  pages={496--500},
  year={2024},
  organization={IEEE}
}

@article{bie2022unsupervised,
  title={Unsupervised speech enhancement using dynamical variational autoencoders},
  author={Bie, Xiaoyu and Leglaive, Simon and Alameda-Pineda, Xavier and Girin, Laurent},
  journal={IEEE/ACM Transactions on Audio, Speech, and Language Processing},
  volume={30},
  pages={2993--3007},
  year={2022},
  publisher={IEEE}
}

@inproceedings{baby2021speech,
  title={Speech dereverberation using variational autoencoders},
  author={Baby, Deepak and Bourlard, Herv{\'e}},
  booktitle={ICASSP 2021-2021 IEEE International Conference on Acoustics, Speech and Signal Processing (ICASSP)},
  pages={5784--5788},
  year={2021},
  organization={IEEE}
}

@article{lemercier2023storm,
  title={Storm: A diffusion-based stochastic regeneration model for speech enhancement and dereverberation},
  author={Lemercier, Jean-Marie and Richter, Julius and Welker, Simon and Gerkmann, Timo},
  journal={IEEE/ACM Transactions on Audio, Speech, and Language Processing},
  year={2023},
  publisher={IEEE}
}

@inproceedings{kinoshita2013reverb,
  title={The REVERB challenge: A common evaluation framework for dereverberation and recognition of reverberant speech},
  author={Kinoshita, K. and Delcroix, M. and Yoshioka, T. and others},
  booktitle={2013 IEEE Workshop on Applications of Signal Processing to Audio and Acoustics},
  pages={1--4},
  year={2013},
  organization={IEEE}
}

@article{schroeder1965new,
  title={New method of measuring reverberation time},
  author={Schroeder, Manfred R},
  journal={The Journal of the Acoustical Society of America},
  volume={37},
  number={6\_Supplement},
  pages={1187--1188},
  year={1965},
  publisher={Acoustical Society of America}
}

@article{abdulatif2024cmgan,
  title={Cmgan: Conformer-based metric-gan for monaural speech enhancement},
  author={Abdulatif, Sherif and Cao, Ruizhe and Yang, Bin},
  journal={IEEE/ACM Transactions on Audio, Speech, and Language Processing},
  year={2024},
  publisher={IEEE}
}

@article{yoshioka2012generalization,
  title={Generalization of multi-channel linear prediction methods for blind MIMO impulse response shortening},
  author={Yoshioka, Takuya and Nakatani, Tomohiro},
  journal={IEEE Transactions on Audio, Speech, and Language Processing},
  volume={20},
  number={10},
  pages={2707--2720},
  year={2012},
  publisher={IEEE}
}

@inproceedings{richter2024ears,
  title     = {{EARS: An Anechoic Fullband Speech Dataset Benchmarked for Speech Enhancement and Dereverberation}},
  author    = {Julius Richter and Yi-Chiao Wu and Steven Krenn and Simon Welker and Bunlong Lay and Shinji Watanabe and Alexander Richard and Timo Gerkmann},
  year      = {2024},
  booktitle = {{Interspeech 2024}},
  pages     = {4873--4877},
  doi       = {10.21437/Interspeech.2024-153},
  issn      = {2958-1796},
}

@inproceedings{valentini2016investigating,
  title={Investigating RNN-based speech enhancement methods for noise-robust Text-to-Speech.},
  author={Valentini-Botinhao, C. and Wang, X. and Takaki, S. and others},
  booktitle={SSW},
  pages={146--152},
  year={2016}
}

@article{diaz2021gpurir,
  title={gpuRIR: A python library for room impulse response simulation with GPU acceleration},
  author={Diaz-Guerra, D. and Miguel, A. and Beltran, J.},
  journal={Multimedia Tools and Applications},
  volume={80},
  number={4},
  pages={5653--5671},
  year={2021},
  publisher={Springer}
}

@inproceedings{radford2023whisper,
  title={Robust speech recognition via large-scale weak supervision},
  author={Radford, Alec and Kim, Jong Wook and Xu, Tao and Brockman, Greg and McLeavey, Christine and Sutskever, Ilya},
  booktitle={International Conference on Machine Learning},
  pages={28492--28518},
  year={2023},
  organization={PMLR}
}

@article{eaton2016estimation,
  title={Estimation of room acoustic parameters: The ACE challenge},
  author={Eaton, J. and Gaubitch, N. and Moore, A. and others},
  journal={IEEE/ACM Transactions on Audio, Speech, and Language Processing},
  volume={24},
  number={10},
  pages={1681--1693},
  year={2016},
  publisher={IEEE}
}

@inproceedings{iwamoto22_interspeech,
  title     = {How bad are artifacts?: Analyzing the impact of speech enhancement errors on ASR},
  author    = {Kazuma Iwamoto and Tsubasa Ochiai and Marc Delcroix and Rintaro Ikeshita and Hiroshi Sato and Shoko Araki and Shigeru Katagiri},
  year      = {2022},
  booktitle = {Interspeech 2022},
  pages     = {5418--5422},
  doi       = {10.21437/Interspeech.2022-318},
  issn      = {2958-1796},
}

@inproceedings{loshchilov2017decoupled,
  title={Decoupled weight decay regularization},
  author={Loshchilov, I. and Hutter, F.},
  booktitle={ICLR},
  year={2018}
}

@inproceedings{nakatani2008blind,
  title={Blind speech dereverberation with multi-channel linear prediction based on short time Fourier transform representation},
  author={Nakatani, Tomohiro and Yoshioka, Takuya and Kinoshita, Keisuke and Miyoshi, Masato and Juang, Biing-Hwang},
  booktitle={2008 IEEE International Conference on Acoustics, Speech and Signal Processing},
  pages={85--88},
  year={2008},
  organization={IEEE}
}

@inproceedings{luo2018real,
  title={Real-time single-channel dereverberation and separation with time-domain audio separation network.},
  author={Luo, Yi and Mesgarani, Nima},
  booktitle={Interspeech},
  pages={342--346},
  year={2018}
}

@inproceedings{mysore2011non,
  title={A non-negative approach to semi-supervised separation of speech from noise with the use of temporal dynamics},
  author={Mysore, Gautham J and Smaragdis, Paris},
  booktitle={2011 IEEE International Conference on Acoustics, Speech and Signal Processing (ICASSP)},
  pages={17--20},
  year={2011},
  organization={IEEE}
}

@inproceedings{reddy2020interspeech,
  title     = {The INTERSPEECH 2020 Deep Noise Suppression Challenge: Datasets, Subjective Testing Framework, and Challenge Results},
  author    = {C. Reddy and V. Gopal and R. Cutler and others},
  year      = {2020},
  booktitle = {Interspeech 2020},
  pages     = {2492--2496},
  doi       = {10.21437/Interspeech.2020-3038},
  issn      = {2958-1796},
}

@article{varga1993assessment,
  title={Assessment for automatic speech recognition: {II}. NOISEX-92: A database and an experiment to study the effect of additive noise on speech recognition systems},
  author={Varga, A. and Steeneken, H.},
  journal={Speech Communication},
  volume={12},
  number={3},
  pages={247--251},
  year={1993},
  publisher={Elsevier}
}

@article{wang2025vinp,
  author={Wang, P. and Fang, Y. and Li, X.},
  journal={IEEE Transactions on Audio, Speech and Language Processing}, 
  title={VINP: Variational Bayesian Inference With Neural Speech Prior for Joint ASR-Effective Speech Dereverberation and Blind RIR Identification}, 
  year={2025},
  volume={33},
  number={},
  pages={4387-4399},}

@article{traer2016statistics,
  title={Statistics of natural reverberation enable perceptual separation of sound and space},
  author={Traer, James and McDermott, Josh H},
  journal={Proceedings of the National Academy of Sciences},
  volume={113},
  number={48},
  pages={E7856--E7865},
  year={2016},
  publisher={National Academy of Sciences}
}

@misc{wang2026recrirmonauralblindroom,
      title={Blind Room Impulse Response Identification via Reverberant Speech Spectrum Reconstruction}, 
      author={Pengyu Wang and Xiaofei Li},
      year={2026},
      eprint={2509.15628},
      archivePrefix={arXiv},
      primaryClass={eess.AS},
      url={https://arxiv.org/abs/2509.15628}, 
}

@inproceedings{chollet2017xception,
  title={Xception: Deep learning with depthwise separable convolutions},
  author={Chollet, Fran{\c{c}}ois},
  booktitle={Proceedings of the IEEE Conference on Computer Vision and Pattern Recognition},
  pages={1251--1258},
  year={2017}
}

@article{zhang2021survey,
  title={A survey on multi-task learning},
  author={Zhang, Yu and Yang, Qiang},
  journal={IEEE Transactions on Knowledge and Data Engineering},
  volume={34},
  number={12},
  pages={5586--5609},
  year={2021},
  publisher={IEEE}
}

@article{kothapally2024monaural,
  title={Monaural speech dereverberation using deformable convolutional networks},
  author={Kothapally, Vinay and Hansen, John HL},
  journal={IEEE/ACM Transactions on Audio, Speech, and Language Processing},
  volume={32},
  pages={1712--1723},
  year={2024},
  publisher={IEEE}
}

@inproceedings{wang25s_interspeech,
  title     = {{FlowSE: Efficient and High-Quality Speech Enhancement via Flow Matching}},
  author    = {Ziqian Wang and Zikai Liu and Xinfa Zhu and Yike Zhu and Mingshuai Liu and Jun Chen and Longshuai Xiao and Chao Weng and Lei Xie},
  year      = {2025},
  booktitle = {{Interspeech 2025}},
  pages     = {4858--4862},
  doi       = {10.21437/Interspeech.2025-1745},
  issn      = {2958-1796},
}

@inproceedings{gu2024mamba,
  title={Mamba: Linear-time sequence modeling with selective state spaces},
  author={Gu, Albert and Dao, Tri},
  booktitle={First Conference on Language Modeling},
  year={2024}
}

\end{document}